\documentclass[twocolumn,aps,pra,superscriptaddress,nofootinbib,floatfix,longbibliography]{revtex4-2}
\usepackage{xcolor}
\usepackage[colorlinks,bookmarks=false,citecolor=blue,linkcolor=red,urlcolor=blue]{hyperref}
\usepackage{verbatim}
\usepackage{amsmath,amssymb,bm,braket,mathtools}
\usepackage{graphicx,xfrac,appendix}
\usepackage{tikz}
\usepackage[english]{babel}
\makeatletter
\usepackage{epstopdf}
\makeatother

\begin{document}

\title{Topological composite doublon bands in a glide-symmetric superlattice}
\author{Dechi Peng}
\affiliation{Institute of Quantum Precision Measurement, State Key Laboratory of Radio Frequency Heterogeneous Integration, College of Physics and Optoelectronic Engineering, Shenzhen University, Shenzhen 518060, China}
\author{Boning Huang }
\affiliation{Institute of Quantum Precision Measurement, State Key Laboratory of Radio Frequency Heterogeneous Integration, College of Physics and Optoelectronic Engineering, Shenzhen University, Shenzhen 518060, China}
\affiliation{Laboratory of Quantum Engineering and Quantum Metrology, School of Physics and Astronomy, Sun Yat-Sen University (Zhuhai Campus), Zhuhai 519082, China}
\author{Yongguan Ke}
\thanks{keyg@szu.edu.cn}
\affiliation{Institute of Quantum Precision Measurement, State Key Laboratory of Radio Frequency Heterogeneous Integration, College of Physics and Optoelectronic Engineering, Shenzhen University, Shenzhen 518060, China}
\author{Chaohong Lee}
\affiliation{Institute of Quantum Precision Measurement, State Key Laboratory of Radio Frequency Heterogeneous Integration, College of Physics and Optoelectronic Engineering, Shenzhen University, Shenzhen 518060, China}
\date{\today}
\begin{abstract}
We characterize the topology of interaction-induced doublon bands
in a glide-symmetric spin-dependent superlattice using Wilson-loop
eigenphases.
Glide symmetry enforces crossings within an isolated band pair
and exchanges its branches after one Brillouin zone.
Using full two-boson eigenstates, we construct a Wilson loop over
two Brillouin zones in center-of-mass momentum space.
Mirror symmetry quantizes its eigenphases, which distinguish
topological regimes with the same determinant phase.
Tuning the spin-exchange coupling closes and reopens the gap between
two predominantly same-spin doublon band pairs, changing the
topmost pair's eigenphases from $(\pi,\pi)$ to $(0,0)$.
Under open boundary conditions, there is no topological edge state in the band gap regardless of topologically trivial or nontrivial phases.
This is because missing virtual hopping paths generate spin-dependent boundary defects.
Compensating these shifts restores localized in-gap doublon edge states.
This work extends the topological  characterization from single-particle to multiparticle glide-symmetric systems.
\end{abstract}
\maketitle
\section{Introduction}\label{S1}

Topological band theory provides a powerful tool to explore topological states \cite{Thouless1982,Hatsugai1993}.
Symmetry can quantize topological phase of energy bands, giving rise to symmetry protected topological states.
In the well-known Su--Schrieffer--Heeger (SSH) model, the Zak phase of an
isolated band is quantized to $0$ or $\pi$ by inversion symmetry \cite{Su1979,Berry1984,Zak1989,Xiao2010,Asboth2016,Bomantara2026}.
The nontrivial Zak phase supports  topological edge states, known as bulk-edge correspondence.
Both Zak phase and topological edge states have been experimentally probed \cite{Atala2013,He2026Electroacoustic,Chen2025Zak, Poli2015,Kanungo2022,Katz2025,Fried2026}.
When symmetry enforces crossings between bands, the connected bands must instead be treated as a group.
The topological phase of composite bands is described by a matrix-valued Berry connection and a Wilson loop \cite{Wilczek1984,Alexandradinata2014,Moola2026}.
In a spin-dependent superlattice with glide symmetry, a continuously followed branch exchanges with its partner after one Brillouin zone (BZ) and returns after two  BZs\cite{Zhang2017}.
Related glide-symmetric band structures have been realized in an atomic momentum lattice \cite{Mao2026}, and multiband Wilson lines can be probed experimentally \cite{Li2016}.

%
Two-particle interactions can induce novel bound states (also known as doublon) \cite{Winkler2006,Beck2026Extended}, but invalidate the single-particle topological band theory because single-particle quasi-momentum is not conserved.
However, the center-of-mass (c.m.) quasimomentum is a good quantum number if all particles as a whole are shifted by unit cells.
Energies varying with c.m. quasimomentum form multiparticle bands with topological invariants defined in the c.m. quasimomentum space, generalizing topological band theory  to multiparticle cases \cite{Ke2017Wannier,Qin2017Magnon,Qin2018Cotranslation,Lin2023COM}.
Collective symmetry can also quantize the  Zak phase of an isolated doublon band \cite{Lin2020}.
While most studies focus on topological properties related to isolated doublon band \cite{DiLiberto2016,Gorlach2017, DiLiberto2017,Marques2018,Lin2020,Olekhno2020,Salerno2020,Stepanenko2020,Zuo2025,Wang2026Floquet,Zhai2026},   topological characterization of composite doublon bands is less studied \cite{Okuma2023}. 
When generalizing glide symmetry from single-particle to two-particle cases, the doublon bands may be crossing and cannot be separated.
A question naturally arises: how do glide and mirror symmetries constrain the topological phases of composite doublon bands?

Here, we study two repulsively interacting bosons in a
glide-symmetric spin-dependent superlattice.
Using eigenstates of the full two-boson Hamiltonian, we construct
a Wilson loop in c.m. momentum space for doublon composite
bands with one state in each glide sector.
Its eigenphases coincide with the Zak phases of the complete
$4\pi/d$ glide branches, where $d$ is the unit-cell period,
and are quantized to $0$ or $\pi$ by mirror symmetry.
Tuning the spin-exchange coupling closes and reopens the gap
between two predominantly same-spin doublon band pairs, while
the glide-enforced crossings within each pair persist.
Meanwhile, the topmost pair's Wilson-loop eigenphases  change from
$(\pi,\pi)$ to $(0,0)$.
An effective Hamiltonian for the four highest doublon bands
explains this transition and gives an analytical gap-closing
condition, consistent with numerical results.

Doublon edge states not only depend on nontrivial topological phase, but also on the 
symmetries and the unit-cell convention of the termination
\cite{Ryu2002,Rhim2017,Li2026Subsymmetry}.
For doublons, missing virtual hopping paths at an open end
generate boundary energy shifts that can move edge states
into the bulk bands or create additional non-topological edge
states \cite{Bello2016,Pelegri2024}.
In the spin-dependent superlattice studied here, these boundary
defects are spin dependent and cause the absence of doublon edge states.
Compensating the defects in the two-boson Hamiltonian restores localized in-gap doublon edge states.
The breakdown of bulk-edge correspondence originates from interaction-induced defect at the boundaries.

The paper is organized as follows.
Section~\ref{S2} introduces the model and its symmetries.
Section~\ref{S3} identifies the doublon configurations and
composite doublon bands.
Section~\ref{S4} characterizes the topological phases using
Wilson-loop eigenphases and derives an effective prediction
for the phase boundary.
Section~\ref{S5} examines the absence and recovery of doublon
edge states under open boundary conditions.
Section~\ref{S6} presents our conclusions and discusses future
directions.

\section{Model and symmetries}\label{S2}


\begin{figure}[tbp]
	\centering
	 \includegraphics[width=1\columnwidth]{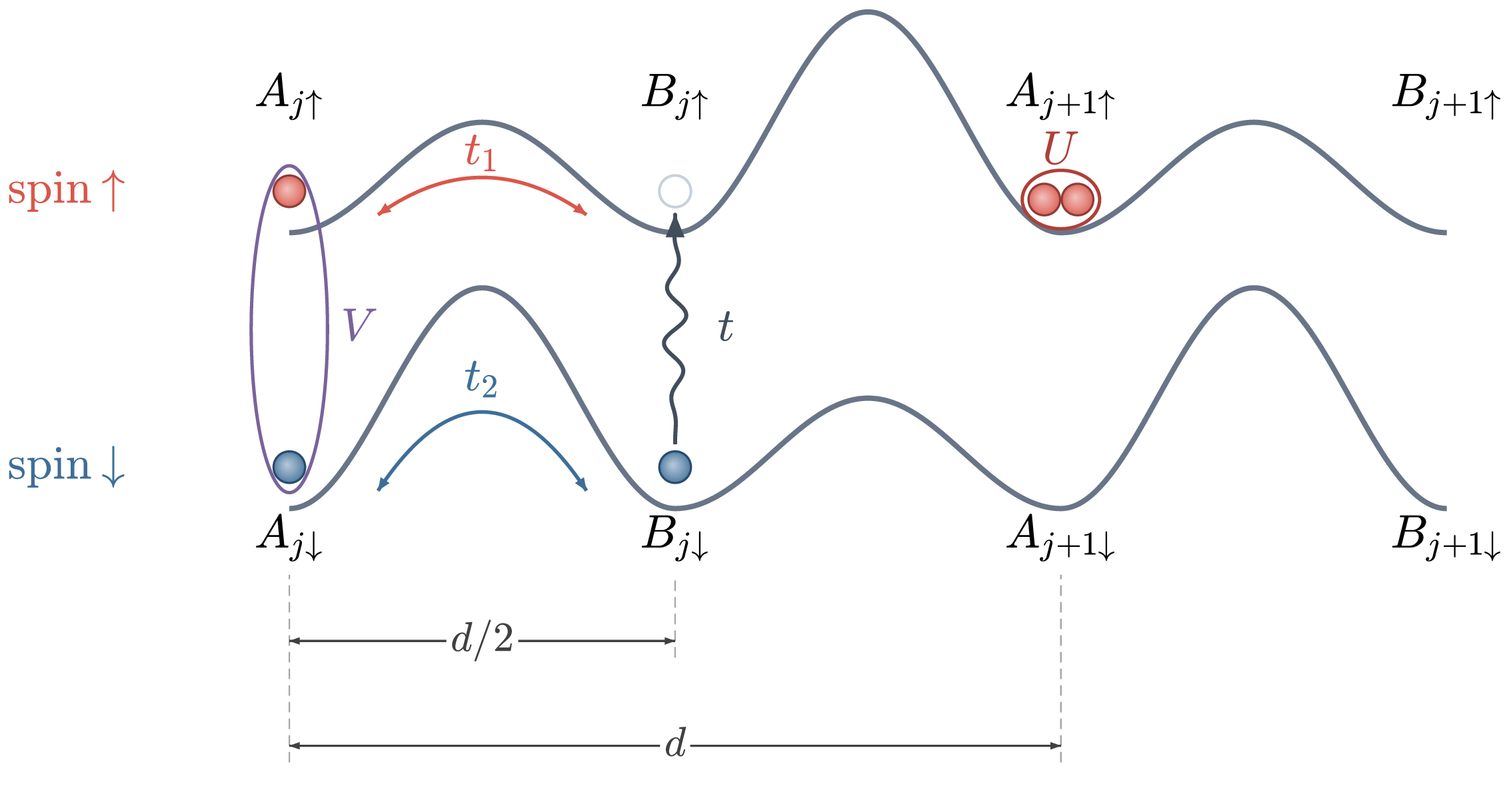}
	\renewcommand\figurename{Fig}
	\caption{Schematics of interacting bosonic particles in spin-dependent superlattice, vertically offset for clarity. A translation of $d/2$ relates the two potentials. Curved double-headed arrows indicate tunneling between neighboring wells with amplitudes $t_1$ and $t_2$, which alternate in opposite orders for the two spin states. The vertical wavy line denotes the local spin-exchange coupling $t$. Coral and blue circles represent spin-up and spin-down particles. The opposite-spin doublon at $A_j$ and the same-spin doublon at $A_{j+1}$ illustrate the local interaction configurations $V$ and $U$, respectively.}\label{fig:model}
\end{figure}

We consider $N$ interacting bosonic atoms in a spin-dependent dimerized superlattice with $L$
unit cells; see Fig.~\ref{fig:model}. 
Such systems are readily realized in  optical lattices of ultracold atoms~\cite{Zhang2017}.
Two hyperfine states of atoms are regarded as spin-up and spin-down, which feel polarization-dependent potentials.
For individual spin components, the motion of an atom can be described by the well-known Su-Schrieffer-Heeger model characterized by inter- and intra-cell couplings.  
Spin-up and spin-down components are coupled by microwave.
The interaction between atoms can be tuned by Feshbach resonance, regardless of the same or opposite spin components.
The motion of two atoms is governed by the following Hamiltonian
\begin{equation}
\begin{aligned}
\hat H_2={}&\sum_j\Big[t_1\hat a_{j\uparrow}^\dagger\hat b_{j\uparrow}+t_1\hat b_{j\downarrow}^\dagger\hat a_{j+1,\downarrow}+t_2\hat b_{j\uparrow}^\dagger\hat a_{j+1,\uparrow}\\
&+t_2\hat a_{j\downarrow}^\dagger\hat b_{j\downarrow}+t\hat a_{j\uparrow}^\dagger\hat a_{j\downarrow}+t\hat b_{j\uparrow}^\dagger\hat b_{j\downarrow}+\mathrm{H.c.}\Big]\\
&+\sum_\xi\Big[\frac U2\sum_\sigma\hat n_{\xi\sigma}(\hat n_{\xi\sigma}-1)+V\hat n_{\xi\uparrow}\hat n_{\xi\downarrow}\Big].
\end{aligned}
\label{eq1}
\end{equation}
Here $\xi=(j,\alpha)$ labels a spatial site and
$\hat n_{\xi\sigma}=\hat n_{j,\alpha,\sigma}$.
The derivations of the tight-binding Hamiltonian~\eqref{eq1} from a continuum model are given in Appendix~\ref{app:continuum-to-lattice}.
Here, $\hat a_{j\sigma}$ and $\hat b_{j\sigma}$ annihilate a boson in the sublattices $A$ and $B$ of the $j$th cell with spin index $\sigma=\uparrow,\downarrow$, respectively. 
The length of a unit cell is $d$, which is set as $1$.
The positions of a boson in the sublattices $A$ and $B$ of the $j$ cell are \(x_{jA}=jd\) and \(x_{jB}=(j+1/2)d\) for both spins, respectively. 
We denote the number operators as \(\hat n_{j,\alpha,\sigma}\), with \(\hat n_{j,A,\sigma}=\hat a_{j\sigma}^\dagger\hat a_{j\sigma}\) and \(\hat n_{j,B,\sigma}=\hat b_{j\sigma}^\dagger\hat b_{j\sigma}\). 
The amplitudes $t_1,t_2$ alternate in opposite orders for different spin components, $t$ denotes the local spin-exchange coupling between the two spin states at the same site, and $U,~V$ are the on-site interactions of atoms with the same and opposite spin components, respectively.
%
Since the total particle number is conserved, we restrict
our analysis to the subspace of  two bosons ($N=2$) with
repulsive interactions $U,V\geq0$.
In numerical calculations, we set \(t_1=-1\) and \(t_2=-0.1\), and energies are measured in units of \(E_0=|t_1|\), which are omitted for brevity. 

Under periodic boundary conditions, the interacting Hamiltonian possesses translation, glide and mirror symmetries.
For translation symmetry, the system is invariant if all particles are translated by one unit cell.
We can define a translation operator $\hat T_d$ as
\begin{align}
\hat T_d\hat a_{j\sigma}^\dagger\hat T_d^{-1}&=\hat a_{j+1,\sigma}^\dagger,
\label{eq:translation-action-A}\\
\hat T_d\hat b_{j\sigma}^\dagger\hat T_d^{-1}&=\hat b_{j+1,\sigma}^\dagger,
\label{eq:translation-action-B}
\end{align}
which satisfies $[\hat H_2, \hat T_d]=0$.
For glide symmetry, the system is invariant if all particles are translated by half a unit cell and each spin is flipped. 
We can define a glide operator $\hat G$ as
\begin{align}
\hat G\hat a_{j\sigma}^\dagger\hat G^{-1}&=\hat b_{j\bar\sigma}^\dagger,
\label{eq:glide-action-A}\\
\hat G\hat b_{j\sigma}^\dagger\hat G^{-1}&=\hat a_{j+1,\bar\sigma}^\dagger.
\label{eq:glide-action-B}
\end{align}
Here, $\bar\uparrow=\downarrow$ and $\bar\downarrow=\uparrow$.
The glide operator also satisfies \([\hat H_2,\hat G]=0\).
The glide symmetry is related to the translational symmetry.
Applying the glide operation twice translates every particle by one cell, $\hat G^2=\hat T_d$. 
The lattice also has mirror symmetry about the center of an
intracell $A$-$B$ bond. This reflection sends $x$ to $d/2-x$
and leaves the spin unchanged. We define the mirror operator as
\begin{align}
\hat M\hat a_{j\sigma}^\dagger\hat M^{-1}&=\hat b_{-j,\sigma}^\dagger,
\label{eq:mirror-action}\\
\hat M\hat b_{j\sigma}^\dagger\hat M^{-1}&=\hat a_{-j,\sigma}^\dagger,
\label{eq:mirror-action-B}
\end{align}
with cell indices modulo $L$.
It satisfies $\hat M^2=\mathcal I$, $[\hat H_2,\hat M]=0$, and
\begin{equation}
\hat M\hat G\hat M^{-1}=\hat G^{-1}.
\label{eq:mirror-glide-algebra}
\end{equation}

The translation, glide and mirror symmetries give some constraints on the eigenstates.
In the subspace of two bosons, we introduce the center-of-mass position as $X=(x_1+x_2)/2$ and relative coordinate as $R=x_1-x_2$, with $x_1$ and $x_2$ being the positions of the two bosons.
According to the generalized Bloch theorem, the eigenfunctions satisfy $\psi_{K}(X+d,R)=e^{iKd}\psi_{K}(X,R)$, where $K$ is the c.m. quasimomentum. 
The quasimomentum is related to the eigenvalues of the translation symmetry,
\(\hat T_d|\psi_K\rangle=e^{-iKd}|\psi_K\rangle\).
Because of $\hat G^2=\hat T_d$, the eigenvalues of the glide operator are given by
\begin{equation}
\chi_s(K)=s e^{-iKd/2},
\label{eq:glide-eigen}
\end{equation}
where $s=\pm 1$ labels the glide sectors.
The opposite glide eigenvalues are connected to each other after shifting the c.m. quasimomentum by one BZ,
\(\chi_s(K+2\pi/d)=\chi_{-s}(K)\).
After two BZs, both of the glide eigenvalues return to themselves
\(\chi_s(K+4\pi/d)=\chi_{s}(K)\).
%
We refer to a branch of a Bloch band followed at a fixed glide label $s=\pm 1$ as a glide branch. 
In the bulk Bloch bands, a continuously followed glide branch therefore returns to itself only after two BZs. 

Mirror reflection maps the quasimomentum $K$ to $-K$.
At the BZ boundary, $K=\pi/d$ and $K=-\pi/d$ belong
to the same quasimomentum sector. 
In this sector, $\hat G^2=\hat T_d=-\mathcal I$, and hence
$\hat G^{-1}=-\hat G$.
Together with Eq.~\eqref{eq:mirror-glide-algebra},
this gives $\{\hat M,\hat G\}=0$ within this sector.
Let $|\psi_{K,s}\rangle$ be a simultaneous eigenstate
of $\hat H_2$ and $\hat G$, with energy $E$ and glide
eigenvalue $\chi_s(K)$. Since $[\hat H_2,\hat M]=0$ and $\{\hat M,\hat G\}=0$, the reflected state $M|\psi_{K,s}\rangle$ satisfies
\begin{eqnarray}
\hat H_2\hat M|\psi_{K,s}\rangle
&=&E\hat M|\psi_{K,s}\rangle,\nonumber \\
\hat G\hat M|\psi_{K,s}\rangle
&=&-\chi_s(K)\hat M|\psi_{K,s}\rangle.
\label{eq:mirror-glide-partner}
\end{eqnarray}
Thus, the reflected state  has the same energy and the
opposite glide eigenvalue. Because $\hat G$ is unitary,
the two states are orthogonal. The combined glide and
mirror symmetries therefore enforce a degeneracy between
opposite-glide states at the BZ boundary \cite{Zhang2017}.


\section{Composite doublon bands}\label{S3}
\begin{figure}[tbp]
	\centering
\includegraphics[width=\columnwidth]{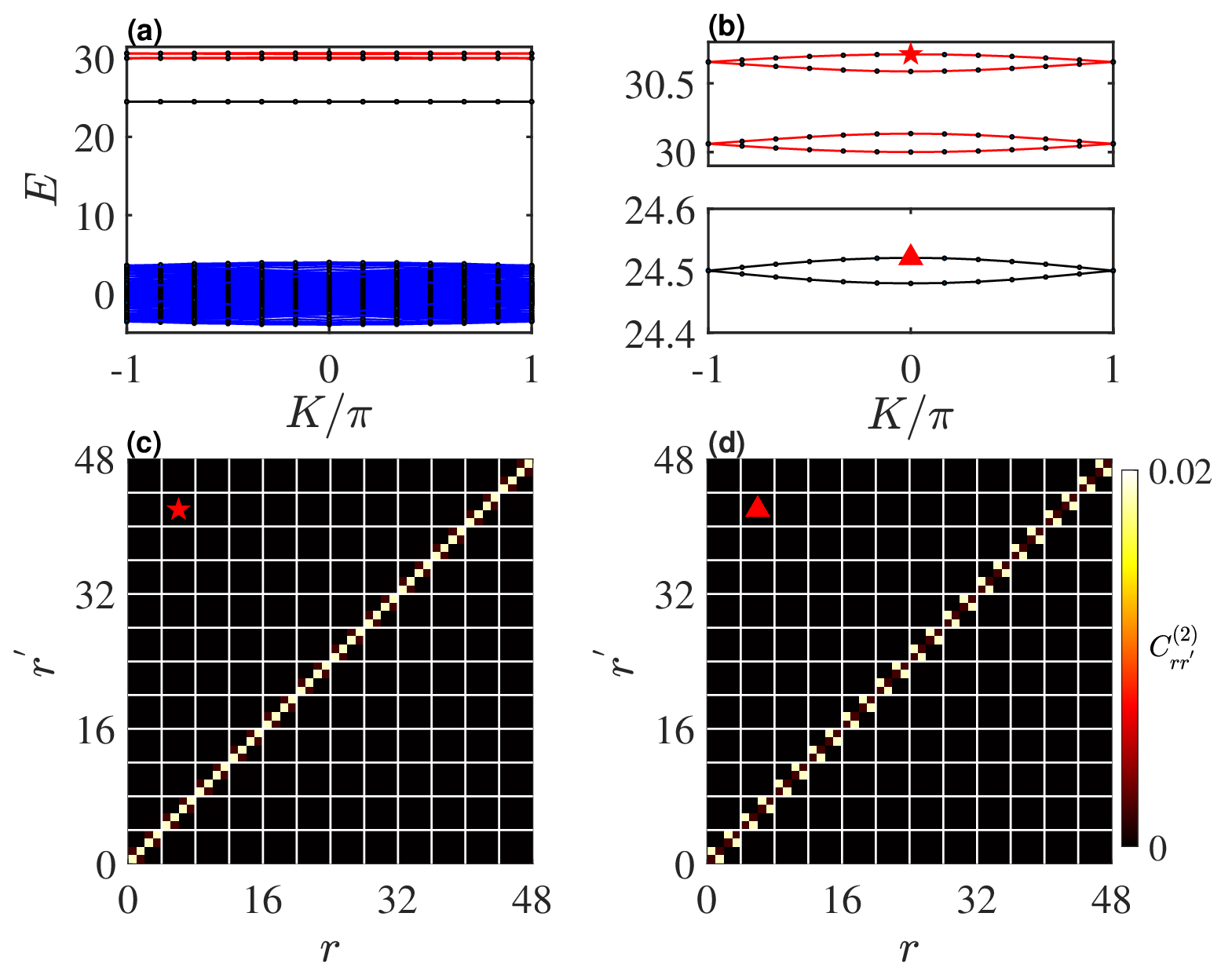}
	 \renewcommand\figurename{Fig}
	\caption{(a), (b) Two-particle bands in c.m. quasimomentum space, and (c), (d) normalized two-particle correlation functions.  (b) shows enlarged view of the six doublon branches. (c),(d) Normalized two-particle correlation functions \(C^{(2)}_{rr'}\) of eigenstates marked by star and triangle in (b), respectively. Orbital order within a cell is \((A_\uparrow,A_\downarrow,B_\uparrow,B_\downarrow)\). The parameters are chosen as \(L=12\), \(t=0.9\), \(U=30\), \(V=25\), \(t_1=-1\), and \(t_2=-0.1\)}
\label{fig:bound-bands}
\end{figure}

Guided by the above symmetries, we explicitly analyze the energy bands and the properties of a doublon.
Under periodic boundary conditions, we can diagonalize the Hamiltonian $\hat H_2|\psi_{n,K_m}\rangle=E_n(K_m)|\psi_{n,K_m}\rangle$ in the sectors of c.m. quasimomentum $K_m=2\pi m/(Ld)$, with $m=0,\ldots,L-1$; see Appendix~\ref{A2} for details. 
The eigenvalues $E_n(K_m)$ form energy bands as c.m. quasimomentum changes; see Fig.~\ref{fig:bound-bands}(a) and its high energy regions in Fig.~\ref{fig:bound-bands}(b).
The other parameters are chosen as $U=30$, $V=25$, $t=0.9$ and $L=12$.
The energy bands contain scattering-state bands (blue) and six doublon bands (red and black).
While two bosons are almost independent for scattering states, we focus on doublon states where two bosons form a correlated bound pair. 
Fig.~\ref{fig:bound-bands}(b) shows details of the six doublon bands, four upper bands near $U$ and two middle bands near $V$. 
They form three band pairs, each with a glide-enforced crossing pinned to the BZ boundary by the mirror symmetry. 
The eigenstates are doublons with same and opposite spin components for the four upper bands and two middle bands, respectively.

To visualize the two types of doublon in the orbital basis, we evaluate the normalized two-particle correlation function
\begin{equation}
C^{(2)}_{rr'}=\frac{\langle\hat n_r\hat n_{r'}\rangle-\delta_{rr'}\langle\hat n_r\rangle}{N(N-1)},
\label{eq:correlation}
\end{equation}
Here, $r,r'=1,\ldots,4L$ label spin-resolved orbitals ordered as $(A_\uparrow,A_\downarrow,B_\uparrow,B_\downarrow)$ within each cell, and $\sum_{rr'}C^{(2)}_{rr'}=1$. $N(N-1)=2$ is the normalization factor. 
We calculate the normalized correlation function of the eigenstates marked by the red star and triangle in Fig.~\ref{fig:bound-bands}(b); see Fig.~\ref{fig:bound-bands}(c) and (d), respectively.
For the eigenstate marked by the red star, the diagonal term is dominant in the correlation function, indicating a bound pair with the same spin components.
Because of spin exchange, a spin-up doublon can be flipped to a spin-down doublon via a second-order tunneling process, and hence the eigenstate is in an equal superposition of spin-up and spin-down doublons. 
For the eigenstate marked by the red triangle, the off-diagonal term is dominant, indicating a bound pair with opposite spin components.

We can understand these doublon eigenstates with different spin-spin correlations from the local limit ($t_1=t_2=0$).
For two bosons on a single site, we can express a state in the Fock basis of $|n_\uparrow,n_\downarrow\rangle$, where
$n_{\uparrow(\downarrow)}$ denotes  the number of spin-up (down) bosons.
The Hamiltonian in the Fock basis
$\{|2,0\rangle,|1,1\rangle,|0,2\rangle\}$ is given by
\begin{equation}
H_{\rm loc}=
\begin{pmatrix}
U&\sqrt{2}t&0\\
\sqrt{2}t&V&\sqrt{2}t\\
0&\sqrt{2}t&U
\end{pmatrix}.
\label{eq:local-pair}
\end{equation}
Direct diagonalization gives the three eigenenergies $E_\zeta=U$ and $E_\pm=\frac{U+V\pm\mathcal D}{2}$,
where $\mathcal D=\sqrt{\Delta^2+16t^2}$ and $\Delta=U-V>0$.
For $t\ne 0$, the corresponding eigenstates are given by 
\begin{eqnarray}
|\zeta\rangle &=&\frac{|2,0\rangle-|0,2\rangle}{\sqrt{2}},\nonumber \\
|\pm\rangle &=&\frac{\sqrt{2}t\bigl(|2,0\rangle+|0,2\rangle\bigr)
+(E_\pm-U)|1,1\rangle}{\sqrt{4t^2+(E_\pm-U)^2}}.
\label{eq:localstate}
\end{eqnarray}
Thus, $|\zeta\rangle$ contains only same-spin configurations,
while $|\pm\rangle$ mix same-spin and opposite-spin configurations.
Their same-spin weights are $p_{\rm same}^{\zeta}=1$ and $p_{\rm same}^{\pm}
=\frac{1}{2}\left(1\pm\frac{\Delta}{\mathcal D}\right)$.
Each local level occurs on both sublattices and gives rise to a pair of bands when intersite hopping is restored.
For the parameters in Fig.~\ref{fig:bound-bands}, $E_-\simeq24.4$, $E_\zeta=30$, and $E_+\simeq30.6$ approximately locate the centers of the lowest, middle, and highest doublon band pairs, respectively.
The lowest pair is predominantly opposite-spin, whereas the middle and highest pairs are predominantly same-spin.

\section{Wilson loop characterization of topological phases}\label{S4}

\subsection{Topological phase transitions}
\label{sec:gap-closing}

To characterize the topology of the topmost doublon band pair,
we construct its Wilson loop from the exact two-boson Bloch
eigenstates under periodic boundary conditions.
The two bands may cross internally, but the pair must remain
separated from the other bands at each quasimomentum.
We label the selected bands by $n_1$ and $n_2=n_1+1$
in ascending energy order.

Glide symmetry exchanges the two branches after one Brillouin
zone, so a continuously followed branch does not close over
$K:0\to2\pi/d$. Its glide eigenvalue returns to its initial value after
$K:0\to4\pi/d$ [Eq.~\eqref{eq:glide-eigen}].
We therefore use this complete path to construct the Wilson loop,
following the single-particle glide-symmetric SSH ladder in
Ref.~\cite{Zhang2017}, where
$\mathcal W^{(1)}=e^{i\varphi_{\rm Zak}}\mathcal I_2$.
The primitive Brillouin-zone width remains $2\pi/d$.
For the doublon band pair, the Wilson loop is
\begin{equation}
\mathcal W=\mathcal P\exp\left(i\int_0^{4\pi/d}\mathcal A(K)\,dK\right),
\label{eq:continuous-Wilson}
\end{equation}
where $\mathcal P$ denotes path ordering and
\begin{equation}
\mathcal A_{\beta\beta'}(K)=i\langle u_{n_\beta,K}|\partial_K u_{n_{\beta'},K}\rangle
\label{eq:berry-connection}
\end{equation}
is the Berry connection, with $\beta,\beta'=1,2$ indexing the
selected bands. The endpoint identification is specified below.

To evaluate the Wilson loop, we remove the center-of-mass Bloch
factor from the eigenstates of Eq.~\eqref{eq1},
\begin{equation}
|u_{n,K_q}\rangle
=e^{-iK_q\hat X}|\psi_{n,K_m}\rangle,
\label{eq:pbc-cell-periodic-main}
\end{equation}
where $\hat X$ is the center-of-mass position operator. 
We use the mesh $K_q=4\pi q/(Ld)$, with $q=0,\ldots,L$.
At each mesh point, $K_m=2\pi m/(Ld)$ is the allowed momentum
congruent to $K_q$ modulo $2\pi/d$, so $m\equiv2q\pmod L$.
At $K=4\pi/d$, we reuse the same ordered Bloch eigenvectors
as at $K=0$.
Appendix~\ref{sec:pbc-blocks} gives the common $K=0$ basis,
the unitary adjacent-overlap matrices $\widetilde O_q$,
and the endpoint relation.
With this convention, the discrete Wilson loop is
\begin{equation}
\mathcal W=\widetilde O_{L-1}\cdots\widetilde O_0,
\label{eq:static-Wilson}
\end{equation}
with eigenvalues $\{e^{i\phi_1},e^{i\phi_2}\}$.
The phases $\phi_1,\phi_2$ are defined modulo $2\pi$,
and the determinant phase $\arg\det\mathcal W$ is their sum
modulo $2\pi$.
These geometric phases are obtained from stationary-state
overlaps and contain no dynamical contribution
\cite{Li2016,Alexandradinata2014}.
They coincide with the Zak phases of the complete $4\pi/d$
glide branches and are quantized to $0$ or $\pi$ by mirror
symmetry, as derived in Appendix~\ref{sec:mirror-quantization}.

We calculate the phase diagram in the $(t,|U-V|)$ plane for
$N=2$, $L=31$, $U=30$, $t_1=-1$, and $t_2=-0.1$,
with $0\leq V\leq U$.
Each total-momentum sector contains $250$ two-boson levels.
The highest four form the predominantly same-spin doublon bands:
$n=247,248$ constitute the lower pair, and $n=249,250$ the
topmost pair. We therefore use $n_1=249$ and $n_2=250$ in
Eq.~\eqref{eq:berry-connection}.

To examine the spectral signature of the transition, we also
calculate the minimum direct gap between the selected pair and
the band below,
\begin{equation}
E_{\rm gap}(t)=\min_m\Big[E_{n_1}(K_m;t)-E_{n_1-1}(K_m;t)\Big].
\label{eq:zak-external-gap}
\end{equation}
This gap compares energies at the same quasimomentum and need
not equal the global spectral gap between the two band pairs.
For each $|U-V|$, we locate the minima of $E_{\rm gap}(t)$
within $t\in[0,1]$ and identify those satisfying
$E_{\rm gap}(t_c)\leq10^{-7}E_0$ as numerically gapless points.

\begin{figure}[tbp]
\centering
\includegraphics[width=\columnwidth]{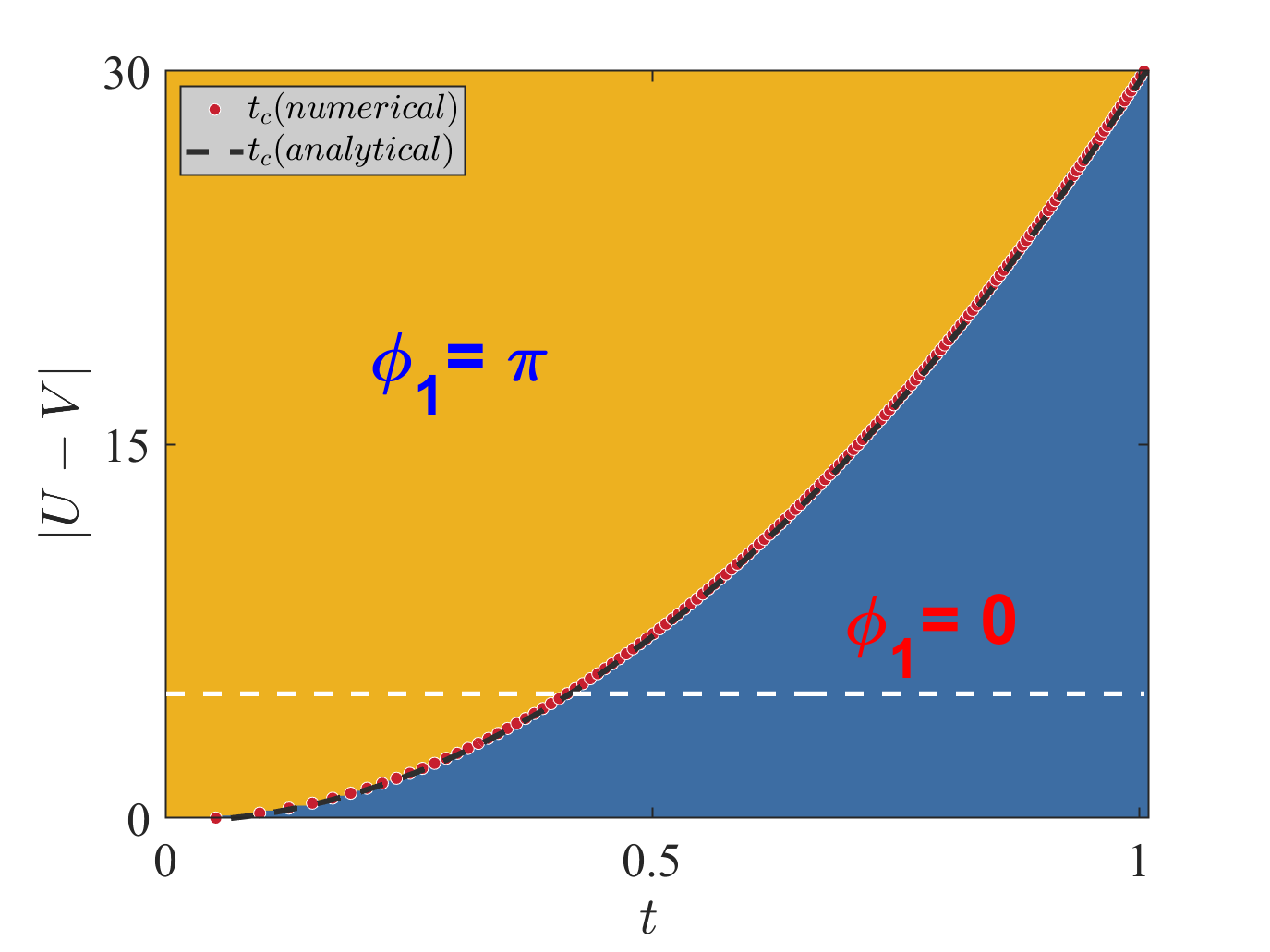}
\renewcommand\figurename{Fig}
\caption{Topological phase diagram of composite doublon bands in the $(t,|U-V|)$ plane. 
Red dots mark the critical couplings $t_c$ at the minimum of $E_{\rm gap}(t)$ in
Eq.~\eqref{eq:zak-external-gap}.
In numerical calculations, $E_{\rm gap}(t_c)\leq10^{-7}E_0$, with the search restricted to $t\in[0,1]$.
The dashed curve is the effective prediction in Eq.~\eqref{eq:tc-local}.
The white dashed line at $|U-V|=5$ marks the cut shown in
Fig.~\ref{fig:zak-gap-scan}.
The parameters are chosen as $N=2$, $U=30$, $0\leq V\leq U$, $t_1=-1$, $t_2=-0.1$, and $L=31$.}
\label{fig:phase-diagram}
\end{figure}

Figure~\ref{fig:phase-diagram} shows the resulting phase diagram.
The background eigenphase $\phi_1$ distinguishes the nontrivial
region with $\phi_1=\pi$ from the trivial region with $\phi_1=0$.
The numerically gapless points, marked by red dots, follow the
boundary between these regions. Thus, the direct-gap criterion
and the Wilson-loop eigenphase identify the same transition
across the parameter plane.

\begin{figure}[tbp]
\centering
\includegraphics[width=\columnwidth]{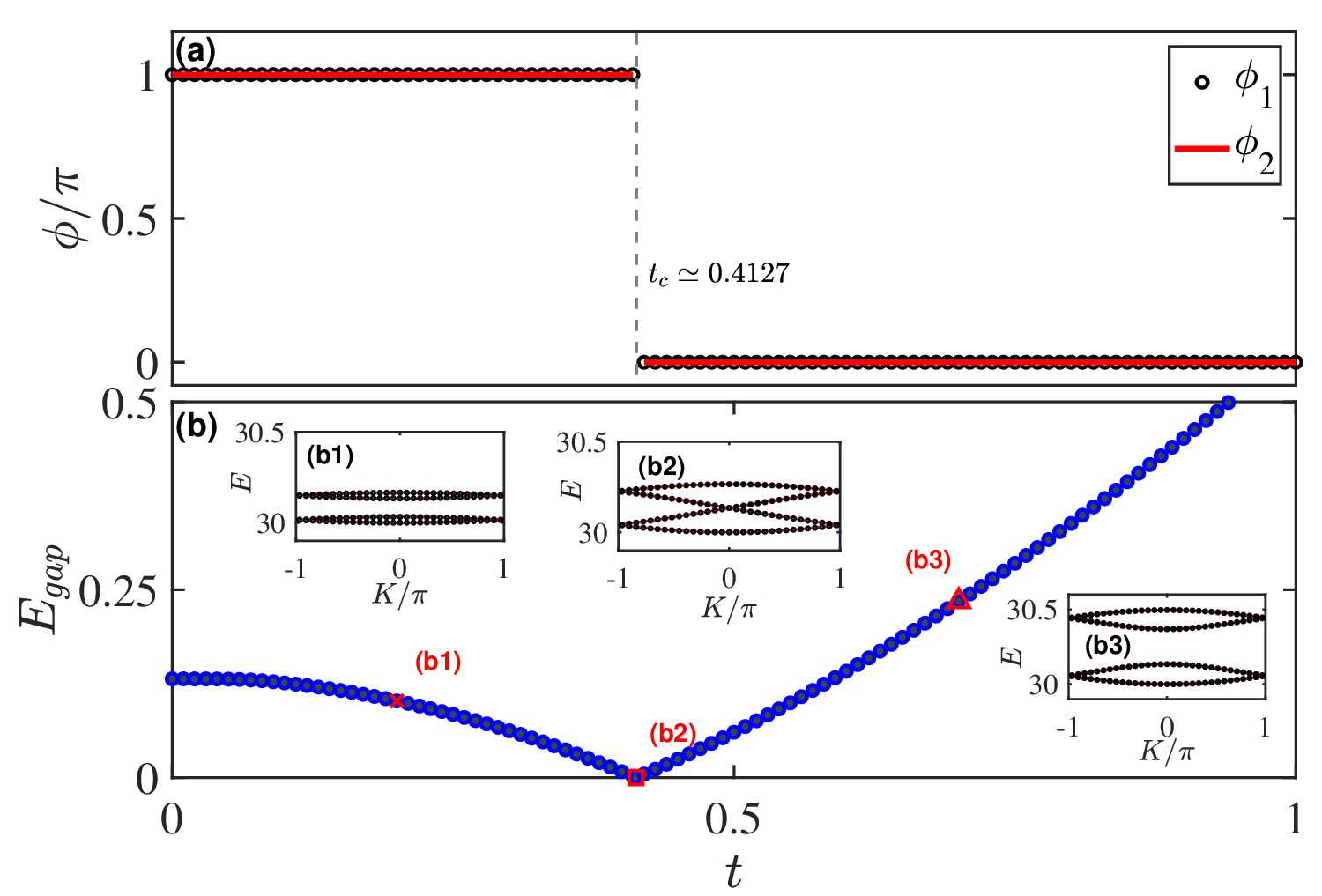}
\renewcommand\figurename{Fig}
\caption{Wilson-loop eigenphases and minimum direct gap versus
$t$.
(a) The two Wilson-loop eigenphases in units of $\pi$.
(b) The minimum direct gap $E_{\rm gap}(t)$ defined in
Eq.~\eqref{eq:zak-external-gap}.
Insets (b1)--(b3) show the four predominantly same-spin doublon
bands at $t=0.2$, $t=t_c$, and $t=0.7$, respectively.
The parameters are chosen as  $N=2$, $L=31$, $U=30$, $V=25$, $t_1=-1$,
and $t_2=-0.1$}
\label{fig:zak-gap-scan}
\end{figure}

To follow the transition in more detail, we examine the
$|U-V|=5$ cut marked by the white dashed line in
Fig.~\ref{fig:phase-diagram}.
Figure~\ref{fig:zak-gap-scan}(a) shows that the Wilson-loop
eigenphases are $(\pi,\pi)$ in the nontrivial regime and
$(0,0)$ in the trivial regime.
The eigenphases distinguish these two regimes, which have
the same determinant phase $0$ modulo $2\pi$.

As $t$ increases, the direct gap narrows, closes, and reopens
[Fig.~\ref{fig:zak-gap-scan}(b)].
The three insets show how this occurs within the four
predominantly same-spin doublon bands.
Before the transition, the lower and upper band pairs remain
separated throughout the sampled momentum range
[Fig.~\ref{fig:zak-gap-scan}(b1)].
At $t=t_c$, the two inner branches meet at $K=0$, and the
topmost pair loses its isolation from the lower pair
[Fig.~\ref{fig:zak-gap-scan}(b2)].
Beyond the transition, the branches separate again and the
topmost pair becomes isolated
[Fig.~\ref{fig:zak-gap-scan}(b3)].
This closing at $K=0$ is distinct from the glide-enforced
crossings within each pair at the BZ boundary.
The simultaneous gap closing and change of the quantized
Wilson-loop eigenphases identify the topological phase
transition in the full two-boson model.

\subsection{Effective doublon Hamiltonian}
\label{sec:effective-prediction}
To interpret the topological phase transition above, we try to construct an effective Hamiltonian for the four highest doublon bands.
In the local limit $(t_1=t_2=0)$,  the four highest doublon bands involve two local states $|+\rangle$ and $|\zeta\rangle$, which are dominated by bound pairs with the same spin components.
When we turn on the inter- and intra-cell couplings $t_{1,2}$, these local states will be coupled across the whole cells.
Constructing the effective Hamiltonian via the two local states relies on strong interactions $U,V\gg t_1,t_2,t$.
We first evaluate the leading second-order processes in the Fock basis $\{|2,0\rangle,|0,2\rangle\}$.
A spatial bond with hopping strength $t_{1,2}$ couples a doublon to its near-neighboring doublon with the same spin components. 
According to second-order perturbation theory \cite{Bello2016,DiLiberto2016,Ke2017Wannier}, the effective intra-(inter-) cell coupling strengths of doublon are given by $J_{1(2)}=2t_{1(2)}^2/U$.

The spin exchange term couples  $|2,0\rangle$ and $|0,2\rangle$ via the virtual state $|1,1\rangle$.
For  large separation $\Delta= U-V\gg t$,  the effective second-order spin-exchange strength is given by $g^{(2)}=2t^2/\Delta$. 
When the spin-exchange strength $t$ becomes comparable to the energy difference $\Delta$, higher-order local
spin-conversion processes become important, and the second-order approximation no longer accurately reproduces the local doublon
energies. 
To account for these processes, we use the exact local
eigenstates $|+\rangle$ and $|\zeta\rangle$ in
Eq.~\eqref{eq:localstate}.
Their combinations $|\widetilde\uparrow\rangle
=\frac{|+\rangle+|\zeta\rangle}{\sqrt{2}}$ and $|\widetilde\downarrow\rangle=\frac{|+\rangle-|\zeta\rangle}{\sqrt{2}}$ approach $|2,0\rangle$ and $|0,2\rangle$ as $t\to0^+$, respectively.
In this basis, the local Hamiltonian has an off-diagonal coupling
\begin{equation}
g=\frac{E_+-U}{2}=\frac{\sqrt{\Delta^2+16t^2}-\Delta}{4}
\label{eq:g-local}
\end{equation}
and equal diagonal elements $U+g$.
For $|t|\ll\Delta$, we can expand $g={2t^2}/{\Delta}-{8t^4}/{\Delta^3}+O\!\left({t^6}/{\Delta^5}\right)$ which recovers $g^{(2)}$ in the leading term.
We therefore replace $g^{(2)}$ with $g$ in the effective spin-exchange strength, and retain the leading spatial couplings $J_1,J_2$ obtained above.
The uniform bulk on-site energy is $\varepsilon=U+J_1+J_2+g$.

With the above modification, we can derive a more precise effective Hamiltonian.
Let $\hat d_{j,\alpha,\sigma}$ annihilate an effective doublon in the channel associated with $|\widetilde\sigma\rangle$
in the $\alpha$th sublattice  of the $j$th cell.
In the channel order $(\uparrow,\downarrow)$, we define hopping matrices $\mathbb T=\operatorname{diag}(J_1,J_2)$ and $\mathbb S=\operatorname{diag}(J_2,J_1)$.
Under periodic boundary conditions, the effective bulk Hamiltonian  is given by
\begin{equation}
\begin{aligned}
\hat H_{\rm eff}^{\rm bulk}&=\sum_{j,\sigma}
\bigl(\mathbb T_{\sigma\sigma}
\hat d_{j,A,\sigma}^\dagger\hat d_{j,B,\sigma}
+\mathbb S_{\sigma\sigma}
\hat d_{j,B,\sigma}^\dagger\hat d_{j+1,A,\sigma}
+\mathrm{H.c.}\bigr) \\
&+\sum_{j,\alpha,\sigma}
\varepsilon \hat d_{j,\alpha,\sigma}^\dagger \hat d_{j,\alpha,\sigma}
+\sum_{j,\alpha} \bigl(g\hat d_{j,\alpha,\uparrow}^\dagger\hat d_{j,\alpha,\downarrow}+\mathrm{H.c.} \bigr) ,
\end{aligned}
\label{eq:Heff-bulk-main}
\end{equation}
where $\alpha=A,B$, $\sigma=\uparrow,\downarrow$ labels the
two effective channels.
This effective Hamiltonian also has the translation, glide, and mirror symmetries.

Using the Fourier transform
$\hat d_{j,\alpha,\sigma}
=L^{-1/2}\sum_K e^{iKjd}\hat d_{K,\alpha,\sigma}$,
with the same cell coordinate for both sublattices, we obtain
the Bloch Hamiltonian in the basis of
$(A_\uparrow,A_\downarrow,B_\uparrow,B_\downarrow)$,
\begin{equation}
H_{\rm eff}(K)=
\begin{pmatrix}
\varepsilon&g&f_1&0\\
g&\varepsilon&0&f_2\\
f_1^*&0&\varepsilon&g\\
0&f_2^*&g&\varepsilon
\end{pmatrix},
\label{eq:Heff-bloch}
\end{equation}
where $f_1=J_1+J_2e^{-iKd}$ and
$f_2=J_2+J_1e^{-iKd}$.
Apart from the uniform energy $\varepsilon$, this matrix has
the same form as the single-particle glide-symmetric SSH ladder
under $(t_1,t_2,t)\mapsto(J_1,J_2,g)$ \cite{Zhang2017}.

At $K=0$, $f_1=f_2=J_1+J_2$, and the four eigenvalues are
$\varepsilon\pm(g+J_1+J_2)$ and
$\varepsilon\pm(g-J_1-J_2)$.
For $J_1,J_2,g\geq0$, the two inner eigenvalues are separated
by $2|g-J_1-J_2|$.
Within this effective model, the central gap at $K=0$ closes when
\begin{equation}
g(t_c)=J_1+J_2.
\label{eq:closing}
\end{equation}
Substituting Eq.~\eqref{eq:g-local} gives
\begin{equation}
t_{c}
=\sqrt{\frac{\Delta}{U}(t_1^2+t_2^2)
+\frac{4(t_1^2+t_2^2)^2}{U^2}}.
\label{eq:tc-local}
\end{equation}
This expression gives an approximate topological phase boundary for the
full two-boson systems. 
To make it clear, in Fig.~\ref{fig:phase-diagram} we also show the analytical curve of transition points (dashed curve), which  agrees well with the numerical result.
For the parameters in Fig.~\ref{fig:zak-gap-scan},  this equation gives $t_{c}\simeq0.4158$, compared with the critical point $0.4127$ obtained from the full Hamiltonian.
However, slight deviations occur near $U=V$, because the effective intra- (inter-) cell hopping strengths also depend on the spin-exchange strength.

\begin{figure}[tbp]
\centering
\includegraphics[width=0.5\textwidth]{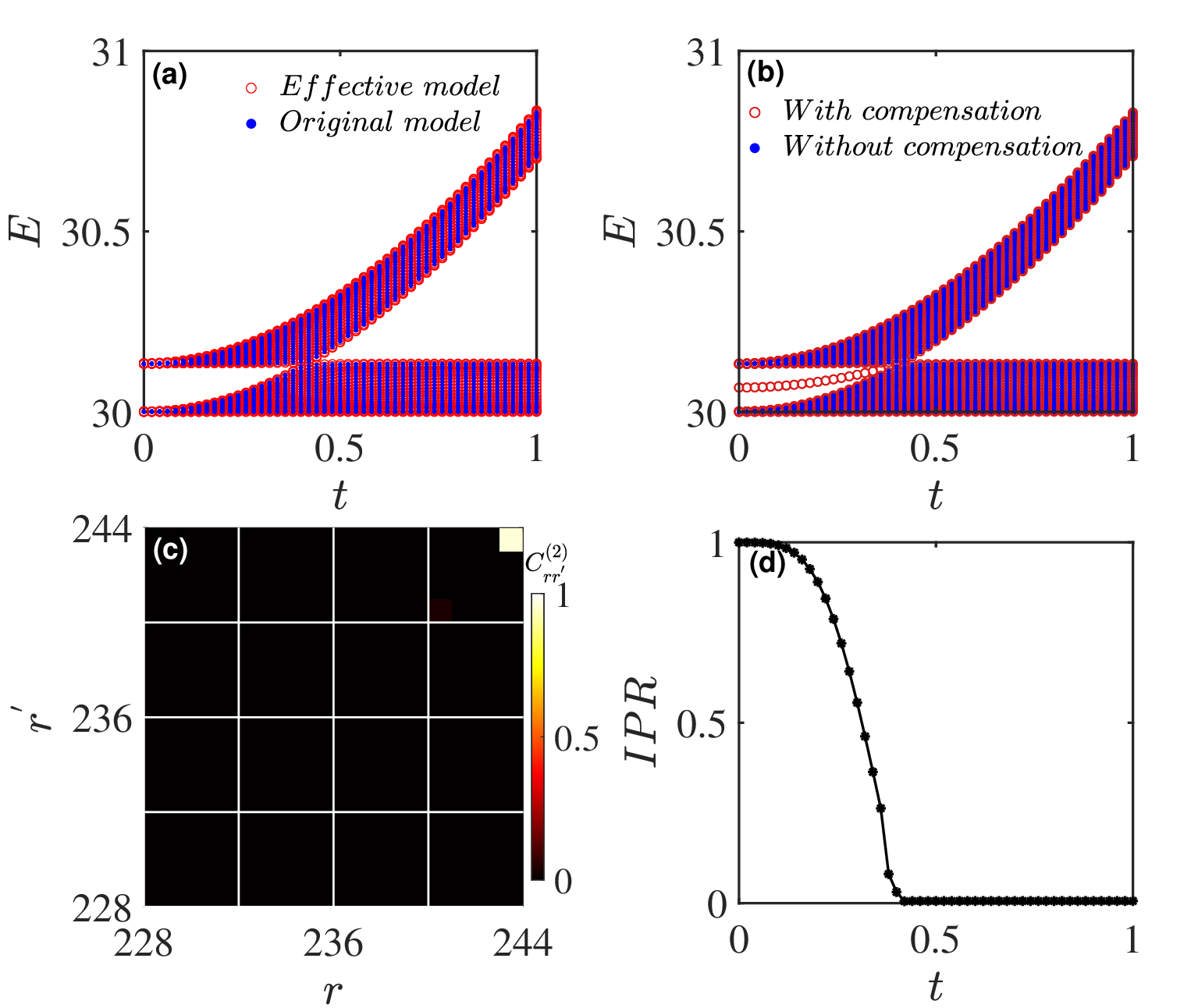}
\renewcommand\figurename{Fig}
\caption{Absence and recovery of doublon edge states around the four highest doublon bands.  (a) Energy spectrum as a function of spin-exchange strength. Blue dots and red circles are obtained by the full  Hamiltonian in Eq.~\eqref{eq1}  and the effective Hamiltonian in Eq.~\eqref{eq:Heff-open}.
(b) Comparison of energy spectrum between original Hamiltonian  $\hat H_2$ without compensation (blue dots) and the compensated two-boson Hamiltonian $\hat H_{\rm comp}$ in Eq.~\eqref{eq:compensation} (red circles).
(c) Normalized two-particle correlation function for the selected doublon edge state of the compensated Hamiltonian at $t=0.18$.
(d) $IPR$ of  the No. $29768$ eigenstate in ascending order as a function of spin-exchange strength. 
All calculations are performed under open boundary conditions. The parameters are chosen as  \(U=30\), \(V=25\), \(t_1=-1\), and \(t_2=-0.1\). Panels (a) and (b) use \(L=12\) and panels (c) and (d) use \(L=61\). }
\label{fig:edge-response}
\end{figure}
\section{Breakdown of bulk-edge correspondence}\label{S5}

\subsection{Absence of  doublon edge states}
\label{sec:open-boundary}
According to bulk-edge correspondence in noninteracting systems, the nontrivial topological bulk bands will always give rise to edge states in the band gap.
After establishing the topological phase diagram, we examine whether  bulk-edge correspondence still holds in our interacting systems. 
To this end, under open boundary conditions we diagonalize the Hamiltonian~\eqref{eq1} as the spin-exchange strength changes.
Since the four upper doublon bands can be topologically nontrivial, we focus on the energy spectrum around the doublon subspace; see blue dots in Fig.~\ref{fig:edge-response}(a).
The parameters are the same as those in Fig.~\ref{fig:zak-gap-scan}(a) except for $L=12$.
The energy gap becomes narrower, closes at a critical point \(t=t_c\), and reopens as \(t\) increases, following the bulk evolution in Fig.~\ref{fig:zak-gap-scan}(b). 
The Zak phase is nontrivial for $t<t_c$.
However, we find that there is no edge state in the central gap between two pairs of doublon bands, regardless of trivial or nontrivial phases.
This indicates the breakdown of conventional bulk-edge correspondence in such an interacting system.

To explain the absence of edge states in the region of the topological phase, we analyze the effective Hamiltonian for doublons under open boundary conditions.
At individual boundaries $(1,A)$ and $(L,B)$, the spin-up doublon loses a return path through a $t_2$ bond, whereas the spin-down doublon loses one through a $t_1$ bond. 
Compared with the onsite energies in the bulk, the loss of a return path results in a defect term at the boundaries,
\begin{equation}
\hat H_{\rm defect}=-\sum_\sigma\delta_\sigma\big(\hat n^{(D)}_{1,A,\sigma}+\hat n^{(D)}_{L,B,\sigma}\big),
\label{eq:edge-defect}
\end{equation}
where $\delta_\uparrow=J_2$, $\delta_\downarrow=J_1$, and $\hat n^{(D)}_{j,\alpha,\sigma}=\hat d_{j,\alpha,\sigma}^\dagger\hat d_{j,\alpha,\sigma}$ counts effective doublons in channel $(j,\alpha,\sigma)$, and $\hat d_{j,\alpha,\sigma}$ is the corresponding annihilation operator. 
%
The spectrum of the effective Hamiltonian closely
reproduces that of the full two-boson Hamiltonian, including
the absence of isolated levels in the central gap
[Fig.~\ref{fig:edge-response}(a)].
This comparison supports the explanation in terms of missing
virtual return paths and the resulting boundary defects.
The effective Hamiltonian and its compensation
are given in Appendix~\ref{sec:open-boundary-effective}.

\subsection{Recovery of doublon edge states}
\label{sec:compensated-boundary}

To recover doublon edge states, we add boundary potentials that cancel $\hat H_{\rm defect}$. By adding one-body boundary potentials, the compensated Hamiltonian is given by 
\begin{equation}
\hat H_{\rm comp}=\hat H_2+\sum_\sigma \frac{\delta_\sigma}{2}(\hat n_{1,A,\sigma}+\hat n_{L,B,\sigma}).
\label{eq:compensation}
\end{equation}
Here, each doublon contains two particles and therefore receives twice the one-body energy shift. 
The chosen potentials thus provide precisely the required compensation $J_2$ or $J_1$ at the retained order.
We diagonalize the compensated two-boson Hamiltonian
$\hat H_{\rm comp}$ in Eq.~\eqref{eq:compensation} under open boundary conditions.
Its energy spectrum around the doublon subspace versus the local
spin-exchange coupling $t$ is shown by the red circles in
Fig.~\ref{fig:edge-response}(b).
The blue dots show the spectrum of the original two-boson
Hamiltonian $\hat H_2$.
Additional energy modes in the band gap appear after compensation, while the bulk spectra are consistent with each other.

The energy modes in the band gap are doublon edge states.
We calculate the normalized two-particle correlation function $C^{(2)}_{rr'}$; see Fig.~\ref{fig:edge-response}(c).
The spin-exchange strength is chosen as $t=0.18$.
Both axes label the spin-resolved orbitals in the order $(A_\uparrow,A_\downarrow,B_\uparrow,B_\downarrow)$ within each cell. 
The dominant diagonal correlation occurs at the right-end orbital $(L,B,\downarrow)$ in the last cell $j=L$, indicating that a spin-down doublon forms an edge state at the right boundary. 

To characterize the localization of doublon edge states, we calculate the generalized inverse participation ratio ($IPR$),
\begin{equation}
IPR_\ell=\sum_{r=1}^{4L}\rho_{\ell,r}^2,
\label{eq:density-IPR}
\end{equation}
where $\rho_{\ell,r}=\langle\psi_\ell|\hat n_r|\psi_\ell\rangle/N$, and $|\psi_\ell\rangle$ is the $\ell$th eigenstate. 
The index $r=1,\ldots,4L$ labels different orbitals, and $\hat n_r$ is the particle-number operator on orbital $r$. 
The normalized density satisfies $\sum_r\rho_{\ell,r}=1$. 
A uniform occupation of all $4L$ orbitals gives vanishing $IPR_\ell=1/(4L)$ as $L$ increases, while localization in fewer orbitals gives finite $IPR$.
For $L=61$, we trace the $IPR$ of the doublon edge state which turns out to be the $29768$th eigenstate in the ascending order; see Fig.~\ref{fig:edge-response}(d).
The other parameters are chosen to be the same as those in Fig.~\ref{fig:edge-response}(b).
At small $t$, the selected state is an in-gap edge state with an $IPR$ close to unity. 
The $IPR$ almost decreases to $0$ as $t$ crosses the transition point, where the doublon edge state disappears.
The transition point is consistent with the critical point of the topological phase transition.
Once again, this recovery of doublon edge states proves that the defect potentials play a key role in the disappearance of edge modes of the original model.

\section{Conclusion and discussion}\label{S6}
We have studied the topology of composite doublon bands formed by two repulsively interacting bosons in a glide-symmetric superlattice.
 Glide symmetry connects the doublon bands into pairs with internal crossings. 
We characterize the topology of the topmost pair using a Wilson loop in center-of-mass momentum space.
 Its eigenphases are the Zak phases accumulated along complete $4\pi/d$ glide branches and are quantized by mirror symmetry. 
Varying the spin-exchange strength closes and reopens the gap between two pairs of  doublon bands, changing the topmost pair's phases from $(\pi,\pi)$ to $(0,0)$. 
We obtain an effective Hamiltonian that can give analytical phase transition points, which agree well with the numerical calculations.
Because of interaction-induced defects at the boundaries, the conventional bulk-edge correspondence breaks down, while doublon edge states are recovered by adding boundary potentials to compensate the defects. 

Future work could extend this study to periodically driven bound pairs with time-glide symmetry, which combines spatial reflection with a half-period time translation \cite{Morimoto2017}.
Periodically driven systems with chiral symmetry can host topological $0$ and $\pi$ edge modes \cite{Asboth2014Floquet}.
It would be interesting to investigate whether repulsively bound pairs with time-glide symmetry support such modes.
Furthermore, it is interesting to observe these novel topological phases of the two particles  in quantum dynamics.

\section*{Acknowledgments}
We thank Ling Lin for helpful discussions. This work is supported by  the National Key Research and Development Program of China (Grant No. 2022YFA1404104), the National Natural Science Foundation of China (Grants No.12275365 and 92476201), the National Key
Research and Development Program of China (Grant
No. 2022YFA1404104), and the Guangdong Provincial
Quantum Science Strategic Initiative (GDZX2204003,
GDZX2305006 and GDZX2405002).

\appendix

{
\section{From the continuum model to the tight-binding Hamiltonian}
\label{app:continuum-to-lattice}

We derive the tight-binding Hamiltonian in Eq.~\eqref{eq1}
by projecting the continuum model of a spin-dependent
superlattice onto localized Wannier orbitals.
For bosons with two hyperfine spin states coupled by a
microwave field \cite{Zhang2017}, the continuum Hamiltonian is
\begin{equation}
\hat H=\int dx\sum_\sigma\hat\psi_\sigma^\dagger[\hat H_\sigma(x)\hat\psi_\sigma+\Omega\hat\psi_{\bar\sigma}]+\hat H_{\rm int},
\label{eq:continuum-app}
\end{equation}
where the common field argument $x$ is suppressed inside
the integral and $\hat H_\sigma(x)=\hat p^2/(2m)+W_\sigma(x)$,
with
\begin{equation}
W_\sigma(x)=-W_S\cos^2\!\left(\frac{2\pi x}{d}\right)+2W_Ls_\sigma\sin\!\left(\frac{2\pi x}{d}\right).
\label{eq:continuum-single-particle-app}
\end{equation}
Here $\hat\psi_\sigma(x)$ annihilates a boson of mass $m$ in
spin state $\sigma=\uparrow,\downarrow$, with
$s_\uparrow=1/2$ and $s_\downarrow=-1/2$;
$\bar\sigma$ denotes the opposite spin.
The short- and long-lattice depths are $W_S>0$ and $W_L$,
the unit-cell period is $d$, and $\Omega$ is the microwave
coupling strength.
The long lattice is red-detuned for spin-up atoms and
blue-detuned for spin-down atoms.
State-dependent optical-lattice control provides such
spin-dependent potentials \cite{Mandel2003}.
The contact interactions are
\begin{equation}
\begin{aligned}
\hat H_{\rm int}=\int dx\Big[&\frac{U_{\rm c}}{2}
\sum_\sigma(\hat\psi_\sigma^\dagger)^2\hat\psi_\sigma^2\\
&+V_{\rm c}\hat\psi_\uparrow^\dagger\hat\psi_\downarrow^\dagger
\hat\psi_\downarrow\hat\psi_\uparrow\Big],
\end{aligned}
\label{eq:contact-int}
\end{equation}
where $U_{\rm c}$ and $V_{\rm c}$ are the one-dimensional
interaction strengths for bosons with the same and opposite
spins, respectively.
The potentials satisfy
\begin{align}
W_\uparrow(x)&=W_\downarrow(x+d/2),
\label{eq:continuum-symmetries-app}\\
W_\sigma(x)&=W_\sigma(d/2-x).
\label{eq:continuum-mirror-app}
\end{align}
These relations give opposite dimerizations for the two spins
and mirror symmetry about the center of an intracell bond.

For a deep lattice, we retain the lowest localized orbital
at each well, with interaction and spin-exchange coupling energies
below the gap to higher orbital excitations.
Expanding the fields in orthonormal, spin-dependent Wannier
orbitals gives
\begin{equation}
\hat\psi_\sigma(x)\simeq\sum_j\left[
w_{jA\sigma}(x)\hat a_{j\sigma}
+w_{jB\sigma}(x)\hat b_{j\sigma}\right].
\label{eq:wannier-projection-app}
\end{equation}
The operators $\hat a_{j\sigma}$ and $\hat b_{j\sigma}$
annihilate bosons on sublattices $A$ and $B$ of cell $j$,
as in the main text.
Keeping nearest-neighbor spatial hopping and same-site
spin-exchange coupling, we obtain the spin-up hopping amplitudes
\begin{align}
t_1&=\int dx\,w_{jA\uparrow}^*(x)\hat H_\uparrow(x)w_{jB\uparrow}(x),
\label{eq:projected-single-particle-app}\\
t_2&=\int dx\,w_{jB\uparrow}^*(x)\hat H_\uparrow(x)w_{j+1,A,\uparrow}(x).
\label{eq:projected-t2-app}
\end{align}
We choose real Wannier functions that respect
Eqs.~\eqref{eq:continuum-symmetries-app} and
\eqref{eq:continuum-mirror-app}.
The half-cell translation then relates the orbitals through
\begin{align}
w_{jB\downarrow}(x)&=w_{jA\uparrow}(x-d/2),
\label{eq:wannier-half-translation-app}\\
w_{j+1,A,\downarrow}(x)&=w_{jB\uparrow}(x-d/2).
\label{eq:wannier-half-translation-A-app}
\end{align}
Substituting these relations and
$W_\downarrow(x)=W_\uparrow(x-d/2)$ into the spin-down
intercell matrix element, and setting $y=x-d/2$, gives
\begin{equation}
\begin{aligned}
&\int dx\,w_{jB\downarrow}^*(x)\hat H_\downarrow(x)w_{j+1,A,\downarrow}(x)\\
&\quad=\int dy\,w_{jA\uparrow}^*(y)\hat H_\uparrow(y)w_{jB\uparrow}(y)=t_1.
\end{aligned}
\label{eq:projected-half-translation-app}
\end{equation}
The same change of variable gives the spin-down intracell
hopping amplitude,
\begin{equation}
\int dx\,w_{jA\downarrow}^*(x)
\hat H_\downarrow(x)w_{jB\downarrow}(x)=t_2.
\label{eq:projected-alternating-hopping-app}
\end{equation}
Thus $t_1$ and $t_2$ alternate in opposite orders for the
two spin components, as in Eq.~\eqref{eq1}.

The microwave field induces the local spin-exchange coupling
\begin{equation}
t=\Omega\int dx\,w_{j\alpha\uparrow}^*(x)w_{j\alpha\downarrow}(x),
\label{eq:projected-spin-coupling-app}
\end{equation}
where $\alpha=A,B$.
Translation and mirror symmetry make $t$ independent of
$j$ and $\alpha$, and a real $\Omega$ gives a real coupling.
The on-site terms of Eq.~\eqref{eq:contact-int} yield
\begin{align}
U&=U_{\rm c}\int dx\,|w_{j\alpha\sigma}(x)|^4,
\label{eq:projected-interactions-app}\\
V&=V_{\rm c}\int dx\,|w_{j\alpha\uparrow}(x)|^2|w_{j\alpha\downarrow}(x)|^2.
\label{eq:projected-V-app}
\end{align}
Translation, mirror, and glide symmetries make these
coefficients site independent and give the same $U$ for
both spins.
We neglect off-site interaction matrix elements.
The diagonal single-particle matrix elements have a common
value, which we subtract as the energy reference.
With $\xi=(j,\alpha)$ and the number operators defined in
Sec.~\ref{S2}, the retained terms give
\begin{equation}
\begin{aligned}
\hat H_2={}&\sum_j\Big[t_1\hat a_{j\uparrow}^\dagger\hat b_{j\uparrow}+t_1\hat b_{j\downarrow}^\dagger\hat a_{j+1,\downarrow}+t_2\hat b_{j\uparrow}^\dagger\hat a_{j+1,\uparrow}\\
&+t_2\hat a_{j\downarrow}^\dagger\hat b_{j\downarrow}+t\hat a_{j\uparrow}^\dagger\hat a_{j\downarrow}+t\hat b_{j\uparrow}^\dagger\hat b_{j\downarrow}+\mathrm{H.c.}\Big]\\
&+\sum_\xi\Big[\frac U2\sum_\sigma\hat n_{\xi\sigma}(\hat n_{\xi\sigma}-1)+V\hat n_{\xi\uparrow}\hat n_{\xi\downarrow}\Big].
\end{aligned}
\label{eq:projected-lattice-app}
\end{equation}
}

\section{Effective doublon Hamiltonian under open boundary conditions}\label{A1}

\subsection{Boundary defects and compensation}
\label{sec:open-boundary-effective}

We give the effective Hamiltonian and the boundary
compensation used in Sec.~\ref{S5}.
The parameters are defined in
Sec.~\ref{sec:effective-prediction}:
$J_{1,2}=2t_{1,2}^2/U$, $g$ from Eq.~\eqref{eq:g-local},
and $\varepsilon=U+J_1+J_2+g$.
The channel index $\sigma=\uparrow,\downarrow$ labels
the local states $|\widetilde\sigma\rangle$ defined there.
In the channel order $(\uparrow,\downarrow)$, the bond
matrices are $\mathbb T=\operatorname{diag}(J_1,J_2)$ and
$\mathbb S=\operatorname{diag}(J_2,J_1)$.

At either end, the missing virtual return path lowers
the doublon on-site energy by $\delta_\uparrow=J_2$
or $\delta_\downarrow=J_1$.
Relative to the bulk energy $\varepsilon$, these losses
produce the boundary defects
\begin{equation}
\hat H_{\rm defect}=-\sum_\sigma\delta_\sigma
\big(\hat n^{(D)}_{1,A,\sigma}+\hat n^{(D)}_{L,B,\sigma}\big),
\label{eq:boundary-defect-app}
\end{equation}
where $\hat n^{(D)}_{j,\alpha,\sigma}
=\hat d_{j,\alpha,\sigma}^\dagger\hat d_{j,\alpha,\sigma}$.
Combining these defects with the bulk terms of
Eq.~\eqref{eq:Heff-bulk-main}, with the closing intercell
bond removed, gives
\begin{equation}
\begin{aligned}
\hat H_{\rm eff}^{\rm open}={}&
\sum_{j=1}^{L}\sum_\sigma
\big(\mathbb T_{\sigma\sigma}
\hat d_{j,A,\sigma}^\dagger\hat d_{j,B,\sigma}
+\mathrm{H.c.}\big)\\
&+\sum_{j=1}^{L-1}\sum_\sigma
\big(\mathbb S_{\sigma\sigma}
\hat d_{j,B,\sigma}^\dagger\hat d_{j+1,A,\sigma}
+\mathrm{H.c.}\big)\\
&+\varepsilon\sum_{j=1}^{L}\sum_{\alpha,\sigma}
\hat n^{(D)}_{j,\alpha,\sigma}+\hat H_{\rm defect}\\
&+\sum_{j=1}^{L}\sum_\alpha
\big(g\hat d_{j,\alpha,\uparrow}^\dagger
\hat d_{j,\alpha,\downarrow}+\mathrm{H.c.}\big).
\end{aligned}
\label{eq:Heff-open}
\end{equation}
This Hamiltonian gives the effective spectrum compared
with the full two-boson spectrum in
Fig.~\ref{fig:edge-response}(a).

At the retained order, the one-body boundary potentials
in Eq.~\eqref{eq:compensation} give the doublon energy
shifts $\delta_\sigma$ and cancel
Eq.~\eqref{eq:boundary-defect-app}.
The compensated effective Hamiltonian is therefore
\begin{equation}
\begin{aligned}
\hat H_{\rm eff,comp}^{\rm open}
&=\hat H_{\rm eff}^{\rm open}
+\sum_\sigma\delta_\sigma
\big(\hat n^{(D)}_{1,A,\sigma}+\hat n^{(D)}_{L,B,\sigma}\big)\\
&=\hat H_{\rm eff}^{\rm open}-\hat H_{\rm defect}.
\end{aligned}
\label{eq:Heff-compensated-app}
\end{equation}
The on-site energy is then uniform and equal to
$\varepsilon$.
After subtracting this energy, the compensated effective
Hamiltonian has chiral symmetry with
$\Gamma=\operatorname{diag}(1,-1,-1,1)$ in the order
$(A_\uparrow,A_\downarrow,B_\uparrow,B_\downarrow)$.
The compensated two-boson spectrum and localization
diagnostics in Fig.~\ref{fig:edge-response}(b)--(d)
show the recovery of in-gap doublon edge states,
supporting the role of the boundary defects in their
absence from the uncompensated spectrum.

\section{Wilson loop under periodic boundary conditions}\label{A2}

\subsection{Common Hilbert space and Wilson loop}
\label{sec:pbc-blocks}

We construct the periodic-boundary Bloch basis of
$\hat H_2$ and express its cell-periodic eigenstates in a
common Hilbert space to evaluate the Wilson loop in
Sec.~\ref{sec:gap-closing}.
The translation operator $\hat T_d$ shifts both particles
by one unit cell.
We choose one normalized Fock state
$|\boldsymbol n_\nu\rangle$ from each translation orbit
and denote its period by $p_\nu$, the smallest positive
integer satisfying
$\hat T_d^{p_\nu}|\boldsymbol n_\nu\rangle
=|\boldsymbol n_\nu\rangle$.
For $K_m=2\pi m/(Ld)$, with $m=0,\ldots,L-1$, the
orthonormal Bloch basis is
\begin{equation}
|\nu;K_m\rangle=\frac{1}{\sqrt{p_\nu}}
\sum_{j=0}^{p_\nu-1}e^{iK_mjd}\hat T_d^j|\boldsymbol n_\nu\rangle,
\label{eq:bloch-basis}
\end{equation}
including only orbits that satisfy $e^{iK_m p_\nu d}=1$.
For two bosons, all orbits have $p_\nu=L$ when $L$ is odd;
orbits with $p_\nu=L/2$ can also occur when $L$ is even.
For each momentum, the basis vectors form the columns of
$\mathcal V_{K_m}$.
Diagonalizing
$H(K_m)=\mathcal V_{K_m}^\dagger\hat H_2\mathcal V_{K_m}$
gives the full-space eigenstates
$|\psi_{n,K_m}\rangle
=\mathcal V_{K_m}\boldsymbol v_n(K_m)$.

For this periodic basis, we label the cells by
$j=0,\ldots,L-1$, with positions $x_{jA}=jd$ and
$x_{jB}=(j+1/2)d$.
Using the c.m. coordinate $X$ defined in Sec.~\ref{S2},
the corresponding two-boson position operator is
\begin{equation}
\hat X=\frac12\sum_{j=0}^{L-1}\sum_{\alpha,\sigma}
x_{j\alpha}\hat n_{j,\alpha,\sigma},
\label{eq:pbc-Q}
\end{equation}
where $\hat n_{j,\alpha,\sigma}$ counts original bosons.
The Wilson-loop calculations in
Figs.~\ref{fig:phase-diagram} and \ref{fig:zak-gap-scan}
use odd $L=31$.
Removing the c.m. Bloch factor preserves periodicity in
each particle coordinate when $e^{iKLd/2}=1$.
We therefore sample the complete glide branch at
\begin{equation}
K_q=\frac{4\pi q}{Ld},
\label{eq:pbc-Wilson-grid}
\end{equation}
with $q=0,\ldots,L$.
For odd $L$, reducing these momenta modulo $2\pi/d$
visits every allowed momentum sector once before returning
to the endpoint.
The transformed states have translation eigenvalue one
and can all be expressed in the $K=0$ basis.
In this common basis,
Eq.~\eqref{eq:pbc-cell-periodic-main} becomes
\begin{align}
\boldsymbol u_{n,K_q}&=\mathcal F_q\boldsymbol v_n(K_m),
\label{eq:pbc-transformed-vector-app}\\
\mathcal F_q&=\mathcal V_0^\dagger e^{-iK_q\hat X}\mathcal V_{K_m},
\label{eq:pbc-basis-map}
\end{align}
where $m\equiv2q\pmod L$.
Since $\mathcal F_q^\dagger\mathcal F_q=\mathcal I$,
this representation preserves the norms and overlaps
of the transformed full-space states.

For the isolated band pair $n_1,n_2=n_1+1$ selected in
the main text, define
$\mathcal U_q=[\boldsymbol u_{n_1,K_q},
\boldsymbol u_{n_2,K_q}]$.
The overlap between adjacent mesh points and its unitary
part are
\begin{align}
O_q&=\mathcal U_{q+1}^\dagger\mathcal U_q,
\label{eq:periodic-overlap-app}\\
\widetilde O_q&=O_q(O_q^\dagger O_q)^{-1/2},
\label{eq:periodic-links-app}
\end{align}
where $q=0,\ldots,L-1$ and the overlap matrices are
assumed invertible.

At the endpoint $K=4\pi/d$, we use the same ordered
Bloch eigenvectors as at $K=0$.
Removing the c.m. Bloch factor then relates the
cell-periodic states through
\begin{equation}
\hat S_4=e^{i4\pi\hat X/d}=(-1)^{\hat n_B},
\label{eq:pbc-sewing}
\end{equation}
where $\hat n_B=\sum_{j,\sigma}\hat n_{j,B,\sigma}$
counts bosons on sublattice $B$.
Each particle on $B$ contributes a factor $-1$ because
of the half-cell offset; each particle on $A$ contributes
$+1$.
In the common basis,
$\mathcal S_4=\mathcal V_0^\dagger\hat S_4\mathcal V_0$,
and the endpoint identification is
$\mathcal U_0^\dagger\mathcal S_4\mathcal U_L
=\mathcal I_2$.
With this convention, the Wilson loop is
\begin{equation}
\mathcal W=\widetilde O_{L-1}\cdots\widetilde O_0,
\label{eq:periodic-Wilson-app}
\end{equation}
whose eigenvalues $e^{i\phi_1}$ and $e^{i\phi_2}$
define the eigenphases modulo $2\pi$.
A change of the band-pair basis that preserves the
endpoint identification conjugates $\mathcal W$ by
the basis change at the starting point, leaving its
eigenvalues invariant.

\subsection{Glide sectors and Zak-phase quantization}
\label{sec:mirror-quantization}

We now relate the Wilson-loop eigenphases to the
Zak phases of the glide branches and show how mirror
symmetry quantizes them.
In the two-boson subspace, the operators defined in
Sec.~\ref{S2} obey $\hat G^2=\hat T_d$,
$\hat M^2=\mathcal I$, and
$\hat M\hat G\hat M^{-1}=\hat G^{-1}$.
Both $\hat G$ and $\hat M$ commute with $\hat H_2$.
Define
$\mathcal G_0=\mathcal V_0^\dagger\hat G\mathcal V_0$
and
$\overline H_q=\mathcal F_q H(K_m)\mathcal F_q^\dagger$,
with $m\equiv2q\pmod L$.
The glide shift of $X$ by $d/2$, together with
$e^{iK_qLd/2}=1$, gives the representation
\begin{equation}
\mathcal G(K_q)=e^{-iK_q d/2}\mathcal G_0,
\label{eq:pbc-glide}
\end{equation}
where $\mathcal G_0^2=\mathcal I$ and
$[\overline H_q,\mathcal G_0]=0$.
Thus the transformed Hamiltonians share the fixed
glide sectors $s=\pm1$ of $\mathcal G_0$.
Glide maps $\hat n_B$ to $2-\hat n_B$, so the
endpoint operator also satisfies
$[\mathcal S_4,\mathcal G_0]=0$.
For a band pair with one state in each sector, the
Wilson loop preserves these two one-dimensional
sectors.
Its eigenvalues are $e^{i\gamma_s}$, where
$\gamma_s$ is the Zak phase accumulated along the
complete $4\pi/d$ glide branch in sector $s$.

In the common $K=0$ basis,
$\mathcal G_0^{-1}=\mathcal G_0$.
The mirror representation
$\mathcal M_0=\mathcal V_0^\dagger\hat M\mathcal V_0$
therefore commutes with $\mathcal G_0$.
Mirror reflection also maps $\hat n_B$ to
$2-\hat n_B$, giving
$[\mathcal M_0,\mathcal S_4]=0$.
Combining reflection with the endpoint identification,
$\mathcal K=\mathcal S_4\mathcal M_0$ reverses
the sampled path,
\begin{equation}
\overline H_{L-q}=\mathcal K\overline H_q\mathcal K,
\label{eq:mirror-pbc-mesh}
\end{equation}
with $\mathcal K^2=\mathcal I$.
For an isolated pair with invertible overlap matrices,
path reversal maps each unitary link to its Hermitian
conjugate in the reversed basis.
After endpoint identification,
$\mathcal S_4\mathcal K=\mathcal M_0$ acts at the
starting point.
The closed Wilson loop therefore satisfies
\begin{equation}
\mathcal M_{\mathcal U}\mathcal W\mathcal M_{\mathcal U}^\dagger=\mathcal W^\dagger,
\label{eq:mirror-pbc-Wilson}
\end{equation}
where
$\mathcal M_{\mathcal U}
=\mathcal U_0^\dagger\mathcal M_0\mathcal U_0$.
Both $\mathcal W$ and $\mathcal M_{\mathcal U}$
preserve the one-dimensional glide sectors.
Within each sector $s=\pm1$, this relation reduces to
\begin{equation}
e^{i\gamma_s}=e^{-i\gamma_s}\quad\Longrightarrow\quad
\gamma_s=0\ \text{or}\ \pi\pmod{2\pi}.
\label{eq:mirror-Zak-discrete}
\end{equation}
Hence the unordered Wilson-loop eigenphases satisfy
$\{\phi_1,\phi_2\}=\{\gamma_+,\gamma_-\}$ modulo
$2\pi$, establishing the quantization used in
Sec.~\ref{sec:gap-closing}.

\bibliography{re}
\end{document}